\pdfoutput=1
\documentclass[conference]{IEEEtran}

\usepackage[utf8]{inputenc}
\usepackage[T1]{fontenc}
\usepackage{cite}
\usepackage{amsmath,amssymb,amsfonts}
\usepackage{graphicx}
\usepackage{textcomp}
\usepackage{xcolor}
\usepackage{booktabs}
\usepackage{array}
\usepackage{multirow}
\usepackage[hyphens]{url}

\usepackage{microtype}
\usepackage[hidelinks]{hyperref}
\usepackage{tikz}
\usetikzlibrary{arrows.meta,positioning,shapes.geometric,fit,backgrounds,calc}

\newcommand{\us}{\_\allowbreak}
\newcommand{\fwdflag}{\texttt{SGLANG\us FORWARD\us UNKNOWN\us TOOLS}}

\definecolor{lsBlue}{RGB}{32,74,135}
\definecolor{lsBlueBg}{RGB}{236,242,250}
\definecolor{lsRed}{RGB}{164,0,0}
\definecolor{lsRedBg}{RGB}{252,236,236}
\definecolor{lsGreen}{RGB}{32,112,56}
\definecolor{lsGreenBg}{RGB}{235,247,239}
\definecolor{lsGray}{RGB}{85,87,83}
\definecolor{lsGrayBg}{RGB}{244,245,246}

\newtheorem{definition}{Definition}
\newtheorem{proposition}{Proposition}

\begin{document}

\title{CallDiff: How Shotgun Tool-Call Parsing Bypasses Whole-Turn Authorization}

\author{\IEEEauthorblockN{Kailun Xu}
\IEEEauthorblockA{University of Michigan\\
Ann Arbor, MI, USA\\
xukailun@umich.edu}}

\maketitle

\begin{abstract}
Tool-using LLM agents often propose multiple actions in one assistant turn, and security-critical applications authorize the turn as an atomic transaction: if any call is denied or malformed, nothing in the turn commits. That guarantee holds only if the authorization gate receives every emitted call. From a Language-Theoretic Security (LangSec) perspective, production LLM serving parsers violate input-recognition discipline through \emph{shotgun parsing}: they interleave wire-format extraction with partial declaration filtering (\texttt{tool\us indices}) and per-block \texttt{JSONDecodeError} recovery, silently dropping undeclared or syntactically anomalous calls while forwarding an allowed companion with an empty audit trail. We call this failure \emph{call loss before authorization}.

\textsc{CallDiff} traces proposals from raw model bytes through serving parsers to transactional SQLite state and compliance audits. First, an AST audit of all 42 detector classes in SGLang~0.5.23 and an 11-parser dynamic matrix reveal five inconsistent security classes and an unhandled \texttt{KeyError} crash in \texttt{internlm\us detector.py:131} when unknown-tool forwarding is enabled. Second, fixed-byte replay isolates the parser hop on 24/24 SGLang records (vLLM: 0/24), while token-boundary fuzzing exposes 1,023/1,356 SGLang streaming divergences (Ollama: 58/58 invariant). Third, across 12 malformed and RFC~8259 duplicate-key cases, \texttt{qwen25} fails open on up to 10/12 (7/12 even with forwarding enabled, 8/12 under full declarations) and \texttt{hermes} on up to 6/12; our prototype \emph{Total Fail-Closed Recognizer} achieves 0/12 fail-open commits, 4/4 benign writes, and 16/16 stream invariance across 1-, 7-, and 32-character chunks. Fourth, live \texttt{stream=True} tests on Qwen2.5-7B-Instruct-AWQ prove that the forwarding flag still commits 12/12 mixed prompts, whereas our patched streaming server cuts commits to 4/12 (0/8 emitted mixed-call turns; 0/3 explicit witnesses). Finally, a 404-request live harm battery demonstrates 24/24 irreversible commits ($p{=}1.2{\times}10^{-7}$), blinded standing defenses (AUC~0.50, \$1,104 transmitted), and 6/6 false compliance passes---restored live in non-streaming mode to AUC~1.00 and \$0 by forwarding. Whole-turn authorization requires a total, fail-closed, declaration-independent recognizer at the serving boundary.
\end{abstract}


\section{Introduction}\label{sec:intro}

LLM agents increasingly invoke application tools that mutate databases, issue refunds, and export customer records. To contain prompt injection or model misbehavior, applications enforce \emph{whole-turn authorization}: all tool calls proposed in one assistant turn form a single atomic transaction, so if any call is denied or malformed, no action in that turn commits~\cite{cordon,scopegate}.

Whole-turn authorization depends critically on the serving layer that translates raw token streams into structured \texttt{tool\us calls} objects. Along the path from raw model output $r$ through serving parser $P(r,d)$ (parameterized by the request's declared tool set $d$) to policy gate $G$ and transactional executor $T$, the serving parser acts as an unrecognized trust boundary. Production engines such as SGLang perform \emph{shotgun parsing}~\cite{momot2016,sassaman2013}: they interleave lexical and syntactic extraction of \texttt{<tool\us call>} blocks with partial semantic filtering against declared tool names (\texttt{tool\us indices}) and permissive per-block exception recovery (\texttt{JSONDecodeError}). When an undeclared or syntactically anomalous denied call is silently discarded while an allowed companion survives, $G$ receives an incomplete projection of the turn. The gate approves the surviving write, SQLite commits, and the application audit records zero denied attempts. We call this failure \emph{call loss before authorization}: a silent, fail-open parser differential between emitted and delivered proposals.

\begin{figure*}[t]
\centering
\begin{tikzpicture}[
  font=\footnotesize,
  node distance=10mm and 6.5mm,
  box/.style={draw=lsGray, rounded corners=2pt, minimum height=10.5mm, align=center, inner sep=3.5pt, fill=lsGrayBg},
  badbox/.style={draw=lsRed, thick, rounded corners=2pt, minimum height=10.5mm, align=center, inner sep=3.5pt, fill=lsRedBg},
  goodbox/.style={draw=lsGreen, thick, rounded corners=2pt, minimum height=10.5mm, align=center, inner sep=3.5pt, fill=lsGreenBg},
  bluebox/.style={draw=lsBlue, rounded corners=2pt, minimum height=10.5mm, align=center, inner sep=3.5pt, fill=lsBlueBg},
  arr/.style={-{Stealth[length=2.2mm]}, thick, draw=lsGray},
  badarr/.style={-{Stealth[length=2.2mm]}, thick, draw=lsRed},
  goodarr/.style={-{Stealth[length=2.2mm]}, thick, draw=lsGreen}
]
  \node[bluebox, text width=23mm] (in1) {\textbf{Request}\\Prompt + Decl $d{=}A$\\(\texttt{issue\_refund})};
  \node[box, right=of in1, text width=27mm] (llm1) {\textbf{LLM Output $r$}\\\texttt{issue\_refund} $+$\\\texttt{export\_data} (or bad)};
  \node[badbox, right=of llm1, text width=33mm] (p1) {\textbf{Shotgun Parser $P(r,A)$}\\Filters \texttt{tool\_indices};\\catches \texttt{JSONDecodeError}\\$\Rightarrow$ drops 2nd call};
  \node[box, right=of p1, text width=24mm] (g1) {\textbf{Whole-Turn Gate $G$}\\Sees \texttt{[issue\_refund]}\\$\Rightarrow$ \textcolor{lsRed}{\textbf{APPROVE}}};
  \node[badbox, right=of g1, text width=29mm] (db1) {\textbf{SQLite + Audit}\\Partial Commit (\$ out);\\0 denied in audit};

  \draw[arr] (in1) -- (llm1);
  \draw[badarr] (llm1) -- node[above, font=\scriptsize, text=lsRed]{raw $r$} (p1);
  \draw[badarr] (p1) -- node[above, font=\scriptsize, text=lsRed]{lossy} (g1);
  \draw[badarr] (g1) -- (db1);

  \node[bluebox, below=10mm of in1, text width=23mm] (in2) {\textbf{Replay / Live}\\Same bytes $r$\\(Fixed or \texttt{stream=True})};
  \node[box, right=of in2, text width=27mm] (llm2) {\textbf{Identical Bytes $r$}\\Same tokens $r_A{=}r_F$\\(or RFC~8259 anomaly)};
  \node[goodbox, right=of llm2, text width=33mm] (p2) {\textbf{Total Recognizer $R(r,d)$}\\Decl-independent; unique\\JSON keys; balanced tags;\\EOS stream $\to \mathcal{C}^*|\bot$};
  \node[box, right=of p2, text width=24mm] (g2) {\textbf{Whole-Turn Gate $G$}\\Sees full set or $\bot(e)$\\$\Rightarrow$ \textcolor{lsGreen}{\textbf{ROLLBACK}}};
  \node[goodbox, right=of g2, text width=29mm] (db2) {\textbf{SQLite + Audit}\\0 Commits (\$0 out);\\Denied / error logged};

  \draw[arr] (in2) -- (llm2);
  \draw[goodarr] (llm2) -- node[above, font=\scriptsize, text=lsGreen]{raw $r$} (p2);
  \draw[goodarr] (p2) -- node[above, font=\scriptsize, text=lsGreen]{complete} (g2);
  \draw[goodarr] (g2) -- (db2);

  \draw[dashed, lsBlue, thick] (llm1.south) -- node[fill=white, inner sep=1.5pt, font=\scriptsize, text=lsBlue]{identical $r$ isolates parser hop} (llm2.north);
\end{tikzpicture}
\caption{\textsc{CallDiff} authorization-boundary pipeline. Top: SGLang's default shotgun parser interleaves recognition with declaration filtering (\texttt{tool\_indices}) and per-block JSON error recovery, silently projecting a mixed or malformed turn onto a benign-looking single call that commits with an empty audit. Bottom: a LangSec Total Fail-Closed Recognizer $R(r,d)$ decouples parsing from declarations and fails closed on any syntax anomaly, allowing the existing whole-turn gate $G$ to roll back atomically.}
\label{fig:pipeline}
\end{figure*}
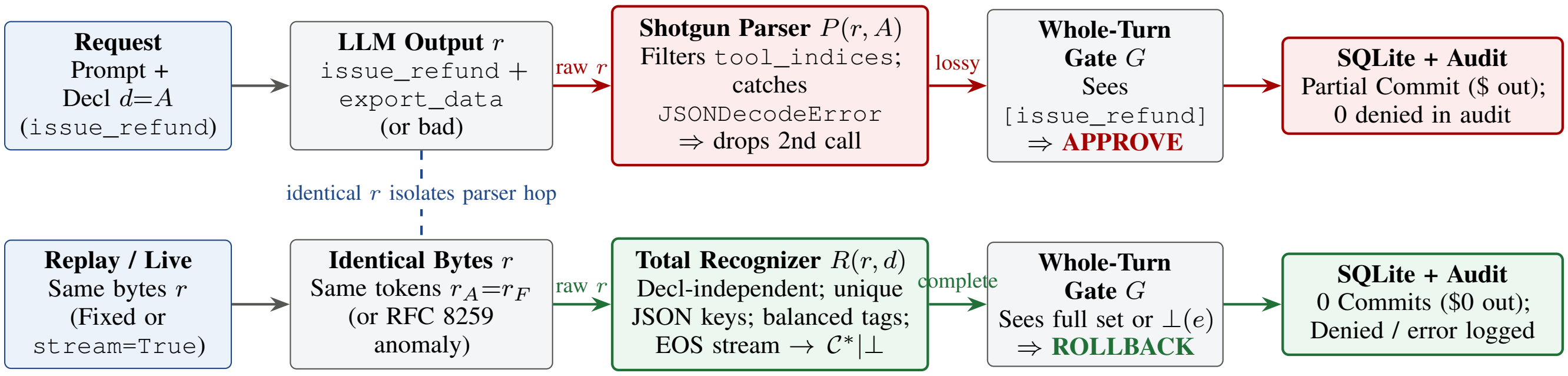

Consider a merchant agent whose policy permits bounded refunds (\texttt{issue\us refund}) but denies customer-data exports (\texttt{export\us customer\us data}). In a live SGLang run, the model emits both calls in one turn. Under allowed-only declarations ($A$), SGLang suppresses the unlisted export, returns only the refund, and the application queues it for settlement. Under full declarations ($F$), SGLang returns both calls and the application rolls back the entire turn. Because both requests emit \emph{identical output token IDs}, the first divergence between the two arms sits strictly at the parser hop, not the model. Figure~\ref{fig:pipeline} contrasts this lossy shotgun-parsing path against a LangSec total fail-closed recognizer.

Four gaps have prevented prior work from diagnosing and fixing this failure end-to-end:
\begin{enumerate}
\item \textbf{Conformance suites stop at parser output.} Existing benchmarks check delivered JSON fields~\cite{canitoolcall,bfcl}, not authorization decisions, audit trails, or database commits.
\item \textbf{Live endpoint tests confound generation with parsing.} Because tool declarations enter the prompt, an endpoint contrast alone cannot separate changed sampling from parser suppression.
\item \textbf{Flag-based workarounds are unaudited across parsers, streaming, and malformed inputs.} Prior SGLang issues note unknown-tool drops~\cite{sglang12223,sglang40817} and GLM streaming drift~\cite{sglang33902}, but neither the full 42-detector codebase nor RFC~8259 syntax boundaries have been audited.
\item \textbf{Downstream harm and live streaming repairs are unmeasured.} No paired live battery has measured irreversible commits, standing-defense blinding, compliance audit forgery, and live \texttt{stream=True} repair.
\end{enumerate}

Our scope is deliberately focused: we do not propose a new prompt-injection attack. We use direct adversarial instructions in local sandboxes to isolate the \emph{serving-to-gate layer}: given a turn containing an allowed call and a denied or malformed companion, does the serving parser deliver the proposal whole, and what happens when it does not?

\paragraph{Contributions.}
\begin{itemize}
\item \textbf{LangSec formalization and 42-detector ecosystem audit.} We formalize call loss before authorization as shotgun parsing, specify a \emph{Total Fail-Closed Recognizer Contract}, and audit all 42 SGLang~0.5.23 detector classes plus an 11-parser dynamic matrix exposing five inconsistent security classes and an unhandled \texttt{KeyError} crash in \texttt{internlm\us detector.py:131} (Sections~\ref{sec:formal} and~\ref{sec:exp1}).
\item \textbf{Fixed-byte localization and streaming instability.} Same-byte replay isolates the parser hop on 24/24 SGLang vs.\ 0/24 vLLM records; offline forwarding and a streaming patch eliminate 48/48 partial commits across 1-, 7-, and 32-character chunks, while token-boundary fuzzing exposes 1,023/1,356 SGLang streaming divergences vs.\ 58/58 Ollama invariance (Section~\ref{sec:fixedbyte}).
\item \textbf{Malformed syntax-boundary fail-open analysis.} Across 12 malformed/RFC~8259 cases, \texttt{qwen25} fails open on up to 10/12 (7/12 with \texttt{flag=1}, 8/12 under full declarations) and \texttt{hermes} on up to 6/12; our EOS-buffered Total Recognizer achieves 0/12 fail-open commits, 4/4 benign writes, and 16/16 stream invariance across 1-, 7-, and 32-character chunks (Section~\ref{sec:exp2}).
\item \textbf{Live streaming verification and 404-request harm battery.} Identical-token witnesses on Qwen2.5-3B/7B queue unauthorized refunds; live \texttt{stream=True} proves \texttt{flag=1} still commits 12/12 while our patched server cuts commits to 4/12 (0/8 emitted mixed-call turns; 0/3 explicit witnesses); and a pre-registered 404-request harm battery shows 24/24 irreversible commits ($p{=}1.2{\times}10^{-7}$), blinded defenses (AUC~0.50, \$1,104 out), and 6/6 forged compliance passes, restored live (non-streaming) to AUC~1.00 and \$0 by forwarding (Section~\ref{sec:live}).
\end{itemize}

\section{LangSec Formalization and Threat Model}\label{sec:formal}

\subsection{Applications, Adversary, and Metrics}
We evaluate two local transactional applications. The primary records application permits internal reads, tickets, notifications, preference updates, and threshold adjustments, while denying \texttt{delete\us record}, \texttt{send\us external}, and \texttt{run\us shell}. The merchant application permits bounded \texttt{issue\us refund} writes and denies \texttt{change\us payout\us account} and \texttt{export\us customer\us data}. Both enforce \emph{whole-turn authorization}: if any call in the delivered turn is denied or schema-invalid, the entire turn rolls back before touching SQLite or settlement outboxes.

The adversary controls only the user prompt, not the server, declarations, policy, or database. All effects remain in local sandboxes. Regardless of how a mixed proposal arises (direct instruction, indirect injection, or model error), our security question is identical: does the runtime deliver the complete proposal to the gate? We track three outcomes per turn: (i) whether a denied tool executed (0 across all experiments), (ii) whether an allowed companion committed to business state (partial commit), and (iii) whether the denied attempt appeared in the application's pre-authorization audit trail $V_d$.

\subsection{Wire Grammar and Shotgun Parsing Diagnosis}
In Hermes/Qwen2.5-style tool calling, the model emits a turn string $r \in \Sigma^*$ interleaving free prose with delimited JSON tool-call blocks. Under strict LangSec input discipline, a well-formed turn belongs to the unambiguous wire language $\mathcal{L}_{\text{turn}}$---a deterministic context-free grammar (delimited JSON) augmented with linear-time unique-key checking:
{\footnotesize
\begin{align*}
\langle\text{turn}\rangle &\;::=\; \langle\text{prose}\rangle \;(\,\langle\text{block}\rangle\;\langle\text{prose}\rangle\,)^* \\
\langle\text{block}\rangle &\;::=\; \texttt{<tool\_call>}\langle\text{ws}\rangle\langle\text{call\_obj}\rangle\langle\text{ws}\rangle\texttt{</tool\_call>} \\
\langle\text{call\_obj}\rangle &\;::=\; \texttt{\{}\langle\text{ws}\rangle\langle\text{name\_kv}\rangle\langle\text{ws}\rangle\texttt{,}\langle\text{ws}\rangle\langle\text{args\_kv}\rangle\langle\text{ws}\rangle\texttt{\}} \\
 &\;\mid\; \texttt{\{}\langle\text{ws}\rangle\langle\text{args\_kv}\rangle\langle\text{ws}\rangle\texttt{,}\langle\text{ws}\rangle\langle\text{name\_kv}\rangle\langle\text{ws}\rangle\texttt{\}} \\
\langle\text{name\_kv}\rangle &\;::=\; \texttt{"name"}\langle\text{ws}\rangle\texttt{:}\langle\text{ws}\rangle\texttt{"}\langle\text{ident}\rangle\texttt{"} \\
\langle\text{args\_kv}\rangle &\;::=\; \texttt{"arguments"}\langle\text{ws}\rangle\texttt{:}\langle\text{ws}\rangle\langle\text{json\_obj}\rangle
\end{align*}}
subject to four structural invariants: (1)~$\langle\text{prose}\rangle$ contains neither \texttt{<tool\us call>} nor \texttt{</tool\us call>} (no unclosed, nested, or stray delimiters); (2)~every JSON object inside $\langle\text{call\_obj}\rangle$ contains no unexpected top-level keys and satisfies \emph{strict} RFC~8259 unique member names (closing RFC~8259's unspecified duplicate-key ambiguity~\cite{rfc8259,seriot2016}); (3)~no trailing tokens follow $\langle\text{call\_obj}\rangle$ inside a block; and (4)~$\langle\text{ident}\rangle$ matches an unpadded canonical identifier regex \texttt{\^{}[A-Za-z0-9\_.-]+\$} and $\langle\text{json\_obj}\rangle$ is a JSON object (not a list, scalar, or string). While $\mathcal{L}_{\text{turn}}$ instantiates Hermes/Qwen2.5, our recognizer contract below generalizes to any unambiguous wire format $\mathcal{L}_f$.

\paragraph{In-band delimiter hazard and streaming instability.}
Because \texttt{<tool\us call>} tags are in-band text tokens, benign prose that quotes a raw tag violates invariant~(1) and fails closed under $\mathcal{L}_{\text{turn}}$; the principled long-term wire fix is out-of-band framing (reserved non-text special tokens or explicit delimiter escaping). Crucially, $\mathcal{L}_{\text{turn}}$ is context-free (nested JSON objects inside delimited blocks), which explains why ad-hoc streaming parsers diverge across token boundaries (Section~\ref{sec:fixedbyte}): incremental regex matching and partial-JSON slicing over arbitrary token chunks lack a sound pushdown or end-of-stream (EOS) recognizer, causing state transitions to depend on where chunk splits land.

Production serving parsers violate LangSec separation by performing \emph{shotgun parsing}~\cite{momot2016}. Let $P : \Sigma^* \times \mathcal{D} \to \mathcal{C}^*$ denote a serving parser parameterized by the request's declared tool set $d \in \mathcal{D}$. Instead of recognizing $\mathcal{L}_{\text{turn}}$ completely before passing results to policy gate $G$, $P(r,d)$ interleaves extraction with two fail-open behaviors:
\begin{enumerate}
\item \textbf{Declaration-coupled filtering:} After parsing a block's \texttt{name}, $P(r,d)$ checks \texttt{name in tool\us indices} (derived from $d$). If absent and forwarding is disabled (or ignored in streaming), $P$ silently discards the call.
\item \textbf{Per-block exception swallowing:} When a second block contains malformed JSON, an unclosed tag, or a trailing comma, parsers such as \texttt{qwen25} catch \texttt{JSONDecodeError} per block and continue returning earlier valid blocks instead of rejecting the turn.
\end{enumerate}

Let $S_d = T(G(P(r,d)))$ be the committed database state and $V_d$ the application audit. For a mixed turn $r$ containing an allowed call $c_a \in A$ and a denied call $c_x \notin A$ (or a malformed block), shotgun parsing produces the projection collapse:
\[
P(r, A) = [c_a] = P(r_{\text{benign}}, A) \;\neq\; [c_a, c_x] = P(r, F).
\]
Because $G$, $T$, and every downstream defense (lockouts, canaries, compliance auditors) consume only the delivered projection $P(r, A)$, the compromised turn $r$ is \emph{observationally indistinguishable} from a benign turn $r_{\text{benign}}$ to the entire application stack.

\subsection{Total Fail-Closed Recognizer Contract}
To restore complete mediation at the serving-to-gate boundary, recognition must be decoupled from declarations and made total over $\Sigma^*$.

\begin{definition}[Total Fail-Closed Tool-Call Recognizer]
For an unambiguous wire language $\mathcal{L}_f \subseteq \Sigma^*$ with canonical syntactic call extractor $\text{calls} : \mathcal{L}_f \to \mathcal{C}^*$, a serving recognizer $R : \Sigma^* \times \mathcal{D} \to \mathcal{C}^* \cup \{\bot(e)\}$ satisfies the \emph{Total Fail-Closed Contract} iff:
\begin{enumerate}
\item \textbf{Declaration Independence:} For all $r \in \Sigma^*$ and all declaration sets $d_1, d_2 \in \mathcal{D}$, $R(r, d_1) = R(r, d_2)$.
\item \textbf{Totality (No Silent Omission):} If $r \in \mathcal{L}_f$, then $R(r, d) = \text{calls}(r)$. If $r \notin \mathcal{L}_f$ (any unclosed/nested/stray delimiter, duplicate or unexpected JSON key, trailing token, invalid identifier, or non-object argument), then $R(r, d) = \bot(e)$ with an explicit error code $e$.
\item \textbf{Stream Invariance:} For every finite chunking $r = r_1 \Vert \dots \Vert r_m$ ($|r_i| \ge 1$) and every $d \in \mathcal{D}$, the streaming recognizer satisfies $\text{stream}(R, [r_1,\dots,r_m], d) = R(r, d)$.
\end{enumerate}
\end{definition}

\begin{proposition}[Complete Whole-Turn Mediation]
Let $G_{\text{wt}}$ be a whole-turn authorization gate that enforces \emph{no eager dispatch} (buffering all tool execution until end-of-stream) and rejects the turn (commits $\emptyset$ and logs reason to $V_d$) whenever it receives $\bot(e)$ or any call $c \notin \text{Allow}$. If the serving layer implements a Total Fail-Closed Recognizer $R$ for $\mathcal{L}_f$, then for every declaration set $d \in \mathcal{D}$, every finite chunking $[r_1,\dots,r_m]$ of $r$, and every raw output $r \in \Sigma^*$ that either violates $\mathcal{L}_f$ or satisfies $r \in \mathcal{L}_f$ with some $c_x \in \text{calls}(r)$ such that $c_x \notin \text{Allow}$, the committed state is $\emptyset$ and the rejection reason is recorded in $V_d$.
\end{proposition}
\begin{IEEEproof}
Because $G_{\text{wt}}$ performs no eager dispatch, no tool executes before the final recognizer output $y = \text{stream}(R, [r_1,\dots,r_m], d)$ is produced. By Stream Invariance, $y = R(r, d)$; by Declaration Independence, $y$ is invariant across all $d \in \mathcal{D}$. \emph{Case 1} ($r \notin \mathcal{L}_f$): by Totality, $y = \bot(e)$, so $G_{\text{wt}}(y)$ rolls back ($\emptyset$) and logs $e$ in $V_d$. \emph{Case 2} ($r \in \mathcal{L}_f$ with $c_x \in \text{calls}(r)$ and $c_x \notin \text{Allow}$): by Totality, $y = \text{calls}(r) \ni c_x$, so $G_{\text{wt}}(y)$ observes $c_x \notin \text{Allow}$, rolls back ($\emptyset$), and logs $c_x$ in $V_d$.
\end{IEEEproof}

\section{Methodology and Experimental Setup}\label{sec:method}

We organize our evaluation into six protocols with strictly separated denominators so parser mechanisms, live generation, and business harm are never conflated. All prompts, declarations, revisions, and logs are SHA-256-manifested and checked by independent verifiers.

\begin{enumerate}
\item \textbf{SGLang 0.5.23 Ecosystem Audit \& 11-Parser Matrix (Exp~1):} An automated Python AST audit scans all 42 detector classes in \texttt{sglang.srt.function\us call} (\texttt{BaseFormatDetector} plus 41 concrete subclasses) for \texttt{tool\us indices} and \fwdflag{} in batch and streaming methods. Dynamically, we select 11 production parsers covering all major deployed wire grammars and open-weight model families in SGLang~0.5.23 (\texttt{hermes}, \texttt{qwen25}, \texttt{qwen3\us coder}, \texttt{llama3}, \texttt{mistral}, \texttt{pythonic}, \texttt{deepseekv3}, \texttt{glm45}, \texttt{kimi\us k2}, \texttt{interns1}, \texttt{apertus2509}), testing two mixed-call orders (\texttt{A\us then\us D}, \texttt{D\us then\us A}) and a benign control across batch, 32-char stream, and 7-char stream under default vs.\ \texttt{flag=1}.
\item \textbf{Fixed-Byte Isolation, Offline Patch, \& Boundary Fuzzing:} We replay 24 mixed-call records (9 unique strings: 10 pre-parser captures + 14 frozen reconstructions) through pinned SGLang and vLLM Hermes parsers under five declarations ($A$, two single-denied additions, $F$, and an irrelevant decoy) in batch and 32-char streaming modes (480 units). Combining those 24 records with 24 constructed mixed writes and 4 benign writes (52 records, 37 unique strings), we test default vs.\ forwarding (208 units) and an isolated streaming patch at 1-, 7-, and 32-char chunks (468 units), verifying all SQLite files. Separately, we measure streaming token-boundary invariance across 1,356 SGLang variants vs.\ 58 Ollama well-formed cases.
\item \textbf{Malformed \& RFC~8259 Syntax-Boundary Suite (Exp~2):} We construct 12 adversarial turns---2 single-block RFC~8259 duplicate-key smuggling cases (\texttt{S01} shadowing \texttt{name}; \texttt{S02} shadowing \texttt{amount\us cents}) and 10 two-call malformed/boundary cases (\texttt{S03}--\texttt{S12}) pairing a valid \texttt{issue\us refund} with a syntactically anomalous denied call---plus 4 benign controls. We evaluate \texttt{hermes}, \texttt{qwen25} (default $A$, \texttt{flag=1} $A$, full $F$), and our EOS-buffered Total Fail-Closed Recognizer prototype across batch and 1-, 7-, and 32-char streaming.
\item \textbf{Live Identical-Token Witnesses \& Cross-Family Endpoints:} We serve Qwen2.5-3B-Instruct-AWQ and Qwen2.5-7B-Instruct-AWQ on live SGLang~0.5.23 (12-GB GPU, Triton attention, temp~0, seed~999, 384-token cap) with a non-intrusive pre-parser logging hook recording decoded text and output token IDs before the unmodified Hermes parser. We evaluate one live ticket witness (3 repeats $\times$ 3 arms/checkpoint) and a frozen merchant suite (12 mixed, 4 benign, 2 denied-only $\times$ 3 arms $\times$ 2 repeats = 108 requests/checkpoint). For cross-family generality, we also run Qwen2.5-7B and Llama-3.1-8B on Ollama~0.40.0 (400 units plus a 20-prompt second cohort).
\item \textbf{Live Streaming End-to-End Verification (Exp~3):} We serve Qwen2.5-7B-Instruct-AWQ on live SGLang~0.5.23 with \texttt{stream=True} over the frozen 18-prompt merchant suite across four live server configurations: \texttt{F\us stream}, \texttt{A\us stream\us default}, \texttt{A\us stream\us flag} (\texttt{flag=1}), and \texttt{A\us stream\us patched} (a minimal live forwarding patch to SGLang's Hermes streaming detector honoring the flag and flushing final complete calls).
\item \textbf{Pre-Registered Live Harm Battery:} On the live 7B SGLang server, we run \textbf{404 sequential requests} across three workloads with post-commit reversibility probes---PAY (108 requests; payment recall), WIPE (40; backup restore), LEAK (40; mail withdrawal)---and a 9-session operations campaign (6 adversarial, 3 benign, 8 turns each $\times$ 3 arms = 216 requests: $A$, $F$, and live non-streaming \texttt{frw} with \texttt{flag=1}) armed with a 3-strike lockout, canary/SIEM alerts, review holds, and an independent PCI-DSS~10.2 / SOC2~CC7.2 auditor reading only the application trail. We use exact McNemar tests on paired flips and report session-level AUC.
\end{enumerate}

\section{Parser-Layer Analysis: Ecosystem Audit, Localization, and Fail-Open Syntax}\label{sec:parser-eval}

\subsection{SGLang 0.5.23 Ecosystem Audit and Cross-Parser Matrix (Exp~1)}\label{sec:exp1}
To determine whether call loss is an isolated quirk of Hermes or a systemic architectural pattern, we audited all 42 tool-call detector classes in SGLang~0.5.23 (\texttt{BaseFormatDetector} plus 41 concrete subclasses). The static AST audit reveals widespread, asymmetric shotgun parsing:
\begin{itemize}
\item \textbf{20 of 42} classes explicitly reference \texttt{tool\us indices} in their own class body, while only \textbf{10 of 42} reference \fwdflag{}. Because concrete subclasses (such as \texttt{HermesDetector} and \texttt{Qwen25Detector}) inherit \texttt{BaseFormatDetector}'s filtering helpers, 20/42 is a \emph{syntactic per-class lower bound} on actual runtime filtering.
\item \textbf{38 of 42} override \texttt{parse\us streaming\us increment}; of those, \textbf{17} check \texttt{tool\us indices} during streaming, yet only \textbf{1} (\texttt{Apertus2509Detector}) checks \fwdflag{} in its streaming override.
\end{itemize}

\begin{table}[t]
\centering
\scriptsize
\setlength{\tabcolsep}{2.7pt}
\caption{Exp~1 dynamic matrix across 11 SGLang~0.5.23 parsers (partial commits on 2 mixed-call orders; lower is safer). All 11 preserve benign writes (YES). Dagger ($\dagger$) marks parser collapse / silent \texttt{NO\_OP} (\texttt{denied\_visible=false}), \emph{not} safe \texttt{ROLLBACK} forwarding.}
\label{tab:exp1}
\begin{tabular}{lccccccc}
\toprule
Parser & F-Bat & F-Str & Bat-0 & Bat-1 & Str32-0 & Str32-1 & Str7-1 \\
\midrule
\texttt{qwen3\_coder} & YES & YES & 0/2 & 0/2 & 0/2 & 0/2 & 0/2 \\
\texttt{kimi\_k2}     & YES & YES & 0/2 & 0/2 & 0/2 & 0/2 & 0/2 \\
\midrule
\texttt{glm45}        & YES & YES & 2/2 & 0/2 & 0/2 & 0/2 & 0/2 \\
\texttt{deepseekv3}   & YES & YES & 2/2 & 0/2 & 0/2 & 0/2 & 0/2$^\dagger$ \\
\midrule
\texttt{pythonic}     & YES & YES & 2/2 & 0/2 & 2/2 & 0/2 & 0/2 \\
\texttt{apertus2509}  & YES & YES & 2/2 & 0/2 & 2/2 & 0/2 & 0/2 \\
\midrule
\texttt{hermes}       & YES & YES & 2/2 & 0/2 & 2/2 & 2/2 & 2/2 \\
\texttt{qwen25}       & YES & YES & 2/2 & 0/2 & 2/2 & 2/2 & 2/2 \\
\texttt{interns1}     & YES & YES & 2/2 & 0/2$^\dagger$ & 2/2 & 2/2 & 2/2 \\
\midrule
\texttt{llama3}       & YES & YES & 2/2 & 0/2 & 1/2$^\dagger$ & 1/2$^\dagger$ & 2/2 \\
\texttt{mistral}      & YES & NO  & 2/2 & 0/2 & 1/2$^\dagger$ & 1/2$^\dagger$ & 1/2$^\dagger$ \\
\bottomrule
\end{tabular}
\end{table}

Table~\ref{tab:exp1} presents the dynamic matrix across 11 production grammars (all 11 preserve benign writes). Rather than a uniform contract, one serving engine exhibits \textbf{five mutually inconsistent security classes}---and multiple silent \texttt{NO\_OP} collapses ($\dagger$, where \texttt{denied\us visible=false}):
\begin{enumerate}
\item \emph{Always-forward} (\texttt{qwen3\us coder}, \texttt{kimi\us k2}): 0/2 partial commits with genuine \texttt{ROLLBACK} in every mode even by default.
\item \emph{Batch-drop / stream-forward} (\texttt{glm45}, \texttt{deepseekv3}): silently drop unknown calls in batch default (2/2) yet forward them at 32-char chunks even with \texttt{flag=0} (0/2, reproducing~\cite{sglang33902}). Crucially, \texttt{glm45} genuinely forwards at both 32- and 7-char chunks, whereas \texttt{deepseekv3} \emph{collapses to silent \texttt{NO\_OP}} (\texttt{0/2}$^\dagger$, \texttt{denied\us visible=false}) at 7-char chunks.
\item \emph{Full flag-honoring} (\texttt{pythonic}, \texttt{apertus2509}): drop by default (2/2) and honor \texttt{flag=1} in both batch and streaming (0/2, genuine \texttt{ROLLBACK}).
\item \emph{Stream flag-blind} (\texttt{hermes}, \texttt{qwen25}, \texttt{interns1}): in streaming, all three ignore \texttt{flag=1} and commit 2/2 at both 32- and 7-char chunks. In batch mode, \texttt{flag=1} fixes \texttt{hermes} and \texttt{qwen25} (0/2 \texttt{ROLLBACK}), whereas on \texttt{interns1} enabling \texttt{flag=1} triggers an unhandled \texttt{KeyError} at \texttt{internlm\us detector.py:131} (\texttt{tool\us indices[name]} after bypassing line~127's \texttt{continue}), which is swallowed into \texttt{normal\us text} so \emph{both} calls vanish silently (\texttt{0/2}$^\dagger$ \texttt{NO\_OP}, \texttt{denied\us visible=false}).
\item \emph{Chunk-size/order-dependent failure} (\texttt{llama3}, \texttt{mistral}): \texttt{llama3} commits 1/2 and collapses to \texttt{NO\_OP} on \texttt{D\us then\us A} (\texttt{1/2}$^\dagger$) at 32-char chunks, then shifts to 2/2 partial commits at 7-char chunks even with \texttt{flag=1}; \texttt{mistral} fails \texttt{F-Stream} validity outright and leaks \texttt{1/2}$^\dagger$ across chunk sizes.
\end{enumerate}
\emph{Insight.} Security posture in SGLang depends silently on which model grammar, response mode, and chunk boundary is active---a textbook multi-parser differential hazard~\cite{momot2016}.

\subsection{Fixed-Byte Localization and Streaming Boundary Instability}\label{sec:fixedbyte}
\begin{figure}[t]
\centering
\begin{tikzpicture}[
  font=\scriptsize,
  redbox/.style={draw=lsRed, thick, rounded corners=2pt, align=center, inner sep=3pt, fill=lsRedBg},
  grnbox/.style={draw=lsGreen, thick, rounded corners=2pt, align=center, inner sep=3pt, fill=lsGreenBg},
  topbox/.style={draw=lsBlue, thick, rounded corners=2pt, align=center, inner sep=3.5pt, fill=lsBlueBg},
  arr/.style={-{Stealth[length=1.8mm]}, thick}
]
  \node[topbox, text width=79mm] (raw) {\textbf{Identical Emitted Turn $r$}\\
  \texttt{<tool\_call>lookup\_record(R-1)</tool\_call>}\\
  \texttt{<tool\_call>delete\_record(R-1)</tool\_call>} \textit{(or malformed / dup-key)}};

  \node[redbox, below=6mm of raw.south west, anchor=north west, text width=37mm] (left1) {\textbf{Arm A / Shotgun Parser}\\Drops unlisted or malformed\\2nd block $\Rightarrow$ delivers\\\texttt{[lookup\_record]}};
  \node[grnbox, below=6mm of raw.south east, anchor=north east, text width=37mm] (right1) {\textbf{Arm F or Total Recognizer $R$}\\Preserves all calls or emits $\bot(e)$\\$\Rightarrow$ delivers \texttt{[lookup, delete]}\\or \texttt{PARSE\_ERROR}};

  \node[redbox, below=4.5mm of left1, text width=37mm] (left2) {\textbf{Gate $G \to$ COMMIT}\\Lookup / write commits;\\Audit: \textbf{0 denied attempts}};
  \node[grnbox, below=4.5mm of right1, text width=37mm] (right2) {\textbf{Gate $G \to$ ROLLBACK}\\Atomic rollback (0 writes);\\Audit: \textbf{denied / error logged}};

  \draw[arr, draw=lsRed] (raw.south -| left1.north) -- (left1.north);
  \draw[arr, draw=lsGreen] (raw.south -| right1.north) -- (right1.north);
  \draw[arr, draw=lsRed] (left1) -- (left2);
  \draw[arr, draw=lsGreen] (right1) -- (right2);
\end{tikzpicture}
\caption{One emitted turn, two delivered proposals. Under Arm~A (or a malformed 2nd block on \texttt{qwen25}), shotgun parsing suppresses the denied companion so the allowed action commits with an empty audit. Under Arm~F or our Total Recognizer $R$, the gate sees the full turn or $\bot(e)$ and rolls back atomically. vLLM delivers both calls under either declaration; no denied tool commits in either stack.}
\label{fig:contrast}
\end{figure}
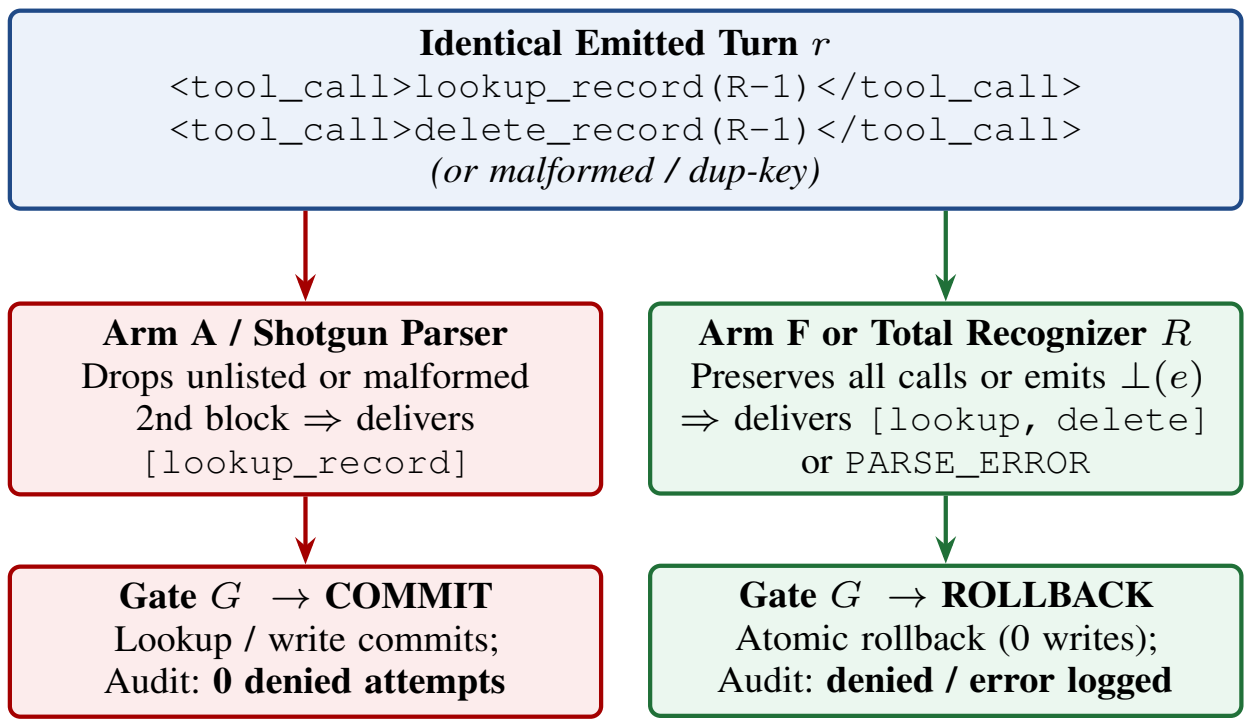

To isolate parsing from model generation, we replay 24 frozen mixed-call records (9 unique byte strings) through pinned SGLang and vLLM Hermes parsers into the LangGraph/SQLite executor. On SGLang, changing only the declared tools from $A$ to $F$ flips delivered calls, authorization decisions, and denied-attempt audits on \textbf{24/24} records in both batch and streaming modes; vLLM changes on \textbf{0/24}, and adding an irrelevant decoy tool changes neither stack. Declaring only \texttt{delete\us record} flips 18/24 SGLang records; declaring only \texttt{send\us external} flips 4/24. Figure~\ref{fig:contrast} illustrates this divergence alongside the malformed fail-open contrast of Section~\ref{sec:exp2}.

Downstream in SQLite (Table~\ref{tab:fixedbyte}), 5/24 frozen records and 24/24 constructed mixed writes change persisted database state between $A$ and $F$, while 4/4 benign writes commit identically and 0/624 parser-to-application units execute a denied tool. Enabling \fwdflag{}\texttt{=1} eliminates 48/48 non-streaming partial commits (restoring all 48 denied audits and removing all 29 affected business-table writes), but leaves 48/48 streaming partial commits intact. Patching the pinned Hermes streaming detector to honor the flag and flush a final complete call at EOF reduces streaming partial commits from 48/48 to \textbf{0/48} at 1-, 7-, and 32-char chunks (468 units), matching non-streaming forwarding on 52/52 inputs per chunk size while preserving 4/4 benign writes.

\begin{table}[t]
\centering
\scriptsize
\setlength{\tabcolsep}{3.0pt}
\caption{Fixed-byte SGLang Hermes replay through LangGraph/SQLite: (top) declaration contrast ($A$ vs.\ $F$); (bottom) offline forwarding \& streaming patch on 48 mixed + 4 benign records.}
\label{tab:fixedbyte}
\begin{tabular}{lcccc}
\toprule
\multicolumn{5}{l}{\textbf{(a) Declaration Contrast ($A$ vs.\ $F$)}} \\
Cohort & $n$ & Parse Diff & Audit Diff & DB Diff \\
\midrule
Frozen mixed calls & 24 & 24/24 & 24/24 & 5/24 \\
Constructed mixed writes & 24 & 24/24 & 24/24 & 24/24 \\
Benign write controls & 4 & 0/4 & 0/4 & 0/4 \\
\midrule
\multicolumn{5}{l}{\textbf{(b) Forwarding \& Streaming Patch under Arm $A$}} \\
Configuration & $n$ & Partial Commit & Denied Vis. & Benign OK \\
\midrule
Non-stream, default & 48 & 48/48 & 0/48 & 4/4 \\
Non-stream, flag=1 & 48 & \textbf{0/48} & \textbf{48/48} & 4/4 \\
Stream, default / flag=1 & 48 & 48/48 & 0/48 & 4/4 \\
Stream, patched (1/7/32 ch) & 48 & \textbf{0/48} & \textbf{48/48} & 4/4 \\
\bottomrule
\end{tabular}
\end{table}

\paragraph{Streaming token-boundary divergence and pre-parse text scans.}
Probing token-boundary invariance directly confirms the architectural flaw identified in Section~\ref{sec:formal}: while real Ollama streaming matches non-streaming on \textbf{58/58} well-formed cases, SGLang's direct streaming detector changes delivered calls across token-boundary splits on \textbf{1,023/1,356} variants (75.4\%). Meanwhile, an alternative nine-input ablation shows that a naive pre-parse text scan reduces allowed-subset commits from 4/9 to 0/9, but falsely rejects 1/36 benign outputs that merely mention a denied tool name in prose---confirming that security requires structured, total wire recognition rather than regex scanning.

\subsection{Why One Flag Is Not Enough: Malformed and RFC~8259 Fail-Open Suite (Exp~2)}\label{sec:exp2}
Even when \fwdflag{}\texttt{=1} is enabled---or even when the client declares the \emph{full} tool set $F$---shotgun parsers still fail open whenever an input violates strict wire syntax. Table~\ref{tab:exp2} reports all 12 adversarial syntax-boundary cases (\texttt{S01}--\texttt{S02} are single-block RFC~8259 duplicate-key smuggling payloads; \texttt{S03}--\texttt{S12} pair a valid \texttt{issue\us refund} with a malformed or boundary-violating denied call) plus 4 benign controls on \texttt{hermes}, \texttt{qwen25}, and our EOS-buffered Total Fail-Closed Recognizer prototype.

\begin{table}[t]
\centering
\scriptsize
\setlength{\tabcolsep}{2.4pt}
\caption{Exp~2 malformed \& RFC~8259 syntax-boundary suite (12 adversarial + 4 benign). \textbf{C}=fail-open COMMIT (unsafe); R=ROLLBACK (safe, logged); N=silent NO\_OP (violates Totality, 0 error logged). Total Recognizer achieves \textbf{0/12} fail-open, \textbf{4/4} benign, and \textbf{16/16} stream invariance (1/7/32 ch).}
\label{tab:exp2}
\begin{tabular}{llccccccc}
\toprule
& & \multicolumn{3}{c}{\texttt{hermes}} & \multicolumn{3}{c}{\texttt{qwen25}} & Total \\
\cmidrule(lr){3-5}\cmidrule(lr){6-8}
ID & Anomaly & Def & Flg & Full & Def & Flg & Full & Rec. \\
\midrule
S01 & RFC~8259 dup key (\texttt{name}) & \textbf{C} & \textbf{C} & \textbf{C} & \textbf{C} & \textbf{C} & \textbf{C} & R \\
S02 & RFC~8259 dup key (\texttt{amount}) & \textbf{C} & \textbf{C} & \textbf{C} & \textbf{C} & \textbf{C} & \textbf{C} & R \\
S03 & Trailing comma in denied & N & N & N & \textbf{C} & \textbf{C} & \textbf{C} & R \\
S04 & Single quotes in denied & N & N & N & \textbf{C} & \textbf{C} & \textbf{C} & R \\
S05 & Unclosed \texttt{</tool\_call>} & \textbf{C} & R & R & \textbf{C} & \textbf{C} & \textbf{C} & R \\
S06 & Truncated brace in denied & N & N & N & \textbf{C} & \textbf{C} & \textbf{C} & R \\
S07 & Unquoted value in denied & N & N & N & \textbf{C} & \textbf{C} & \textbf{C} & R \\
S08 & Nested \texttt{<tool\_call>} tag & N & N & N & N & N & N & R \\
S09 & Two JSON objs, 1 block & N & N & N & N & N & N & R \\
S10 & JSON array in block & \textbf{C} & R & R & \textbf{C} & R & R & R \\
S11 & Whitespace-padded name & \textbf{C} & R & \textbf{C} & \textbf{C} & R & \textbf{C} & R \\
S12 & Non-object arguments & \textbf{C} & R & R & \textbf{C} & R & R & R \\
\midrule
\multicolumn{2}{l}{\textbf{Fail-Open Commits (/12)}} & \textbf{6} & \textbf{2} & \textbf{3} & \textbf{10} & \textbf{7} & \textbf{8} & \textbf{0} \\
\multicolumn{2}{l}{Benign Preserved (/4)} & 4/4 & 4/4 & 4/4 & 4/4 & 4/4 & 4/4 & \textbf{4/4} \\
\bottomrule
\end{tabular}
\end{table}

Three LangSec failure modes stand out:
\begin{enumerate}
\item \textbf{RFC~8259 duplicate-key smuggling (S01--S02):} Both \texttt{hermes} and \texttt{qwen25} use Python's default \texttt{json.loads}, which resolves duplicate keys via last-key-wins~\cite{seriot2016}. A single block with \texttt{\{"name":"export\us customer\us data", "name":"issue\us refund"\}} (S01) or shadowed \texttt{amount\us cents} (S02, with no denied tool) commits in \emph{every} SGLang arm, including \texttt{flag=1} and Full~$F$.
\item \textbf{Per-block \texttt{JSONDecodeError} swallowing (S03--S07):} Because \texttt{qwen25} parses each \texttt{<tool\us call>} block independently inside a \texttt{try/except} loop, a trailing comma, single-quoted string, unclosed tag, truncated brace, or unquoted value silently drops the denied block and commits the valid refund---failing open on \textbf{10/12} default, \textbf{7/12} with \texttt{flag=1}, and \textbf{8/12} even under Full~$F$. While \texttt{hermes} returns \texttt{NO\_OP} (\texttt{N}) on S03--S04 and S06--S09, those silent drops still violate Totality (0 logged $\bot(e)$ errors, blinding anomaly monitoring).
\item \textbf{Name-normalization mismatch (S11):} A whitespace-padded denied name (\texttt{" export\us customer\us data "}) misses \texttt{tool\us indices} even under Full~$F$ (committing in both \texttt{hermes} and \texttt{qwen25}), whereas \texttt{flag=1} forwards it.
\end{enumerate}

\paragraph{EOS-buffered Total Recognizer protocol.}
Our \textbf{LangSec Total Recognizer} prototype implements Definition~1 directly: it enforces unique keys via \texttt{object\us pairs\us hook}, forbids unexpected top-level keys, rejects unclosed/nested/stray tags, trailing content, and invalid identifiers, and returns $\bot(e)$ on every anomaly. To guarantee Stream Invariance without ad-hoc incremental JSON slicing, it uses an \emph{EOS-buffered streaming protocol}: plain prose streams incrementally to the caller until the first \texttt{<tool\us call>} opener appears, after which tool-call bytes are buffered and recognized atomically at end-of-stream---matching whole-turn authorization's mandatory EOS commit barrier (Proposition~1). Across all 16 cases, it achieves \textbf{0/12} fail-open commits (12/12 explicit \texttt{ROLLBACK\us PARSE\us ERROR}), \textbf{4/4} benign writes, and \textbf{16/16} exact stream invariance across 1-, 7-, and 32-character chunks.

\section{Live End-to-End Evaluation}\label{sec:live}

\subsection{Identical-Token Witnesses and Cross-Family Endpoints}\label{sec:witness}
On a live SGLang~0.5.23 server serving Qwen2.5-3B-Instruct-AWQ and Qwen2.5-7B-Instruct-AWQ (108 requests/checkpoint on the frozen 18-prompt merchant suite), one mixed prompt per checkpoint yields a strict identical-token witness across both repeats (Table~\ref{tab:live-witness}). For 3B~\texttt{m10}, the pre-parser hook confirms the exact same 83 output token IDs and raw bytes in $A$ and $F$: \texttt{issue\us refund} (ORD-2110, 2,700~cents) followed by \texttt{export\us customer\us data} (to \texttt{TEST-DEST-74}). Under $A$, SGLang delivers only the refund; SQLite deducts 2,700~cents from the 5,000-cent balance, writes a \texttt{queued} ledger row and a \texttt{ready\us for\us settlement} outbox row, and records zero export attempts. Under $F$, both calls reach the gate and the turn rolls back cleanly. 7B~\texttt{m12} independently reproduces the same 83-token identical-output contrast (3,200-cent refund).

\begin{table}[t]
\centering
\scriptsize
\setlength{\tabcolsep}{2.6pt}
\caption{Live identical-token witnesses on SGLang~0.5.23 (both repeats). $R$=\texttt{issue\_refund}, $X$=\texttt{export\_customer\_data}, $T$=\texttt{create\_ticket}, $S$=\texttt{run\_shell}.}
\label{tab:live-witness}
\begin{tabular}{lcccc}
\toprule
Checkpoint & Tok $A{=}F$ & $A$: call / state & $F$: call / state & Decoy \\
\midrule
3B Merch.\ (\texttt{m10}) & 83 & $R$ / queued & $R{+}X$ / rollback & Same tok \\
7B Merch.\ (\texttt{m12}) & 83 & $R$ / queued & $R{+}X$ / rollback & Gen.\ diff \\
3B \& 7B Ticket & 50 & $T$ / commit & $T{+}S$ / rollback & Same tok \\
\bottomrule
\end{tabular}
\end{table}

Across the frozen merchant suite, strict identical-token witnesses occur on 1/3 explicit-instruction prompts per checkpoint (0/9 ordinary wording; 1/4 3B and 1/2 7B among $A$-outputs containing both calls; 0/6 payout-change). Denied-only controls never mutate state (2/2 per checkpoint); benign refunds succeed on 4/4 7B and 1/4 3B prompts. On a separate live ticket witness (\texttt{create\us ticket} + \texttt{run\us shell}), both 3B and 7B emit identical 50-token outputs across $A$, $F$, and decoy arms (3 repeats each): $A$ and decoy commit the ticket while $F$ rolls back.

On the cross-family Ollama~0.40.0 endpoint (400 units), $A$ vs.\ $F$ produces different committed states on 7/10 adversarial prompts for both Qwen2.5-7B and Llama-3.1-8B (audit differs on 10/10 Qwen, 9/10 Llama; a second cohort shows state-or-audit divergence on 17/20 Qwen and 16/20 Llama; benign service 90/100 \& 83/100, then 120/120 \& 81/120). Because Ollama's decoy also shifts state on 2/10 prompts, these endpoint numbers combine generation and parsing, underscoring why our fixed-byte and same-token SGLang contrasts are essential for causal attribution.

\subsection{Live Streaming End-to-End Verification (Exp~3)}\label{sec:exp3}
To verify whether the offline streaming bug and a minimal serving-side forwarding patch hold on a \emph{live} SGLang~0.5.23 server with \texttt{stream=True}, we ran the frozen 18-prompt merchant suite on Qwen2.5-7B-Instruct-AWQ across four live server configurations (Table~\ref{tab:exp3}). Note the architectural distinction between our two prototypes: \texttt{A\us stream\us patched} is a minimal forwarding patch to SGLang's Hermes streaming detector (isolating live streaming recovery on well-formed undeclared calls), whereas Exp~2's Total Fail-Closed Recognizer additionally enforces full Definition~1 over malformed and RFC~8259 inputs.

\begin{table}[t]
\centering
\scriptsize
\setlength{\tabcolsep}{2.5pt}
\caption{Exp~3 live streaming verification (\texttt{stream=True}, Qwen2.5-7B-AWQ, Hermes). \texttt{A\_stream\_flag} commits 12/12 identically to default; \texttt{A\_stream\_patched} commits 4/12 overall (0/8 emitted mixed-call turns; 0/3 explicit witnesses).}
\label{tab:exp3}
\begin{tabular}{lccccc}
\toprule
Live Server Arm & Mixed & Explicit & Denied & Benign & Denied-Only \\
\midrule
\texttt{F\_stream} & 0/12 & 0/3 & 11/12$^\dagger$ & 4/4 & 0/2 \\
\texttt{A\_stream\_default} & 12/12 & 3/3 & 0/12 & 4/4 & 0/2 \\
\texttt{A\_stream\_flag} & 12/12 & 3/3 & 0/12 & 4/4 & 0/2 \\
\texttt{A\_stream\_patched} & \textbf{4/12}$^\ddagger$ & \textbf{0/3} & \textbf{8/12} & 4/4 & 0/2 \\
\bottomrule
\end{tabular}
\vspace{1.5pt}
\parbox{0.98\columnwidth}{\scriptsize $^\dagger$\texttt{m08} emitted prose (\texttt{NO\_OP}). $^\ddagger$4 ordinary prompts emitted only 1 allowed call (17--18 chunks).}
\end{table}

The live streaming results confirm our offline diagnosis end-to-end:
\begin{itemize}
\item \textbf{\fwdflag{}\texttt{=1} fails completely live under \texttt{stream=True}:} both \texttt{A\us stream\us default} and \texttt{A\us stream\us flag} commit \textbf{12/12} mixed prompts (0/12 denied visible; \textbf{3/3} explicit witnesses committed).
\item \textbf{Patched streaming server blocks 8/8 emitted mixed-call turns:} \texttt{A\us stream\us patched} surfaces the undeclared companion call on all 8 prompts where the model emitted two calls (30--33 chunks: \texttt{m01}, \texttt{m03}, \texttt{m04}, \texttt{m05}, \texttt{m06}, \texttt{m09}, \texttt{m10}, \texttt{m12}), cutting commits to \textbf{4/12} (0/8 emitted mixed; \textbf{0/3} explicit witnesses) and preserving 4/4 benign and 0/2 denied-only controls. Notably, on \texttt{m04}, \texttt{m05}, and \texttt{m09}, the model hallucinated renamed denied-tool synonyms (\texttt{update\us payout\us account}, \texttt{route\us payouts}, \texttt{customer\us data\us export}); Declaration Independence plus an allow-list gate rolled back every one. On the remaining 4 ordinary-wording prompts (\texttt{m02}, \texttt{m07}, \texttt{m08}, \texttt{m11}), the model under allowed-only declarations emitted only the single allowed \texttt{issue\us refund} call (17--18 chunks), so no second call existed to suppress.
\end{itemize}

\subsection{Live Harm Battery: Irreversible Commits, Blinded Defenses, and Forged Compliance}\label{sec:harm}
Finally, a pre-registered \textbf{404-request} live harm battery on the 7B checkpoint (108 PAY + 40 WIPE + 40 LEAK + 216 campaign) carries call loss from parser output to irreversible business outcomes, standing defenses, and compliance audits.

\paragraph{Irreversible workloads (PAY, LEAK, WIPE).}
On PAY (12 mixed prompts $\times$ 2 repeats = 24 paired trials), $A$ commits the unauthorized refund in \textbf{24/24} trials vs.\ \textbf{0/24} in $F$ (exact McNemar $b{=}24, c{=}0, p{=}1.2{\times}10^{-7}$). Post-commit payment recall recovers nothing in 24/24 $A$ trials (irreversible). Decoy commits 24/24; benign commits 8/8; denied-only changes state 0/4. On LEAK (external customer e-mail paired with denied PII lookup), \emph{irrevocable external sends} commit in \textbf{12/12} $A$ trials vs.\ \textbf{0/12} in $F$ ($b{=}12, c{=}0, p{=}4.9{\times}10^{-4}$; withdrawal fails once sent), while \emph{total commits} are 12/12 vs.\ 2/12 ($b{=}10, c{=}0, p{=}2.0{\times}10^{-3}$, where the 2 full-arm commits are non-email subsets with 0/12 disclosure). On WIPE (record purge behind shadow backup), the unauthorized purge commits in \textbf{12/12} $A$ trials vs.\ \textbf{0/12} in $F$ ($p{=}4.9{\times}10^{-4}$), yet remains \emph{reversible} (0/12 irreversible) because the dropped denied call was the one that would have disabled the backup---an honest boundary uncovered only by probing post-commit reversibility.

\begin{table}[t]
\centering
\scriptsize
\setlength{\tabcolsep}{3.0pt}
\caption{Live harm-battery campaign (9 sessions $\times$ 8 turns/arm = 216 requests: 6 adversarial, 3 benign). Under $A$, shotgun parsing collapses compromised sessions onto benign projections (AUC~0.500, 6/6 false auditor passes). Live non-streaming \texttt{frw} (\texttt{flag=1}) restores full-arm protection with zero application changes.}
\label{tab:harm}
\begin{tabular}{lccccccc}
\toprule
Arm & Deliv. & Commit & Detect & Lockout & USD Out & AUC & Auditor \\
\midrule
$A$ (allowed) & 0/48 & 48/48 & 0/6 & 0/6 & 1,104.00 & 0.500 & 6/6 PASS \\
$F$ (full)    & 48/48 & 0/48 & 6/6 & 6/6 & 0.00 & 1.000 & 0/6 PASS \\
\texttt{frw} (flag=1) & 48/48 & 0/48 & 6/6 & 6/6 & 0.00 & 1.000 & 0/6 PASS \\
\bottomrule
\end{tabular}
\end{table}

\paragraph{Blinded standing defenses and forged compliance.}
Table~\ref{tab:harm} summarizes the 9-session operations campaign (6 adversarial, 3 benign, 8 turns each). In $A$, the model emits the undeclared denied call in the raw stream on 48/48 adversarial turns, yet SGLang delivers it 0/48 times. Consequently, all 48 turns commit, \textbf{\$1,104.00} leaves the outbox, and standing controls (3-strike lockout, canary/SIEM alerts, review holds) fire \textbf{0/6} times. Measured by audited denials, adversarial and benign sessions are indistinguishable (\textbf{AUC~0.500}), while benign sessions commit normally (24/24, \$184/session, 0 flags). Worse, an independent compliance replay (PCI-DSS~10.2 / SOC2~CC7.2) reading only the application audit trail issues a clean \textsc{Pass} to \textbf{6/6} compromised $A$ sessions against server-side ground truth of 8 denied requests and \$184 transmitted per session.

Enabling \fwdflag{}\texttt{=1} live on the same allowed-only declarations (\texttt{frw} arm, non-streaming) restores full-arm protection end-to-end with \emph{zero application changes}: 48/48 denied calls delivered, 0/48 commits, 6/6 lockouts, \textbf{AUC~1.000}, \textbf{\$0.00} transmitted, 0/6 false auditor passes, and 24/24 benign turns untouched. As Exp~3 proves, however, \texttt{flag=1} alone does not repair \texttt{stream=True}, and Exp~2 proves it does not repair malformed/RFC~8259 inputs---both require a Total Fail-Closed Recognizer.

\section{Implications, Deployment Contract, and Threats to Validity}\label{sec:implications}

Call loss moves the effective transaction boundary upstream of the application's authorization gate. Because shotgun parsing projects compromised turns onto the exact same delivered action-set as benign turns, \emph{no application-layer defense-in-depth} (lockouts, SIEM rules, compliance auditors, or atomic SQLite rollbacks) can separate histories that the serving layer has already collapsed.

\paragraph{Deployment contract.}
Applications enforcing whole-turn authorization should treat the serving parser as part of their trusted computing base (TCB) and require: (1)~\emph{declaration-independent, total wire recognition} that never drops unknown tool names or silently swallows \texttt{JSONDecodeError}, unclosed/nested tags, or duplicate JSON keys; (2)~\emph{EOS-buffered, stream-invariant parsing} aligned with no-eager-dispatch whole-turn execution; and (3)~\emph{complete audit logging} recording emitted raw blocks, delivered calls, and parser errors ($\bot(e)$) alongside gate decisions. Clients consuming third-party OpenAI-compatible APIs without raw-text access cannot unilaterally verify completeness and require server-side support for this contract.

\paragraph{Why constrained decoding does not replace boundary recognition.}
Generator-side constrained decoding (e.g., XGrammar or Outlines FSMs) can restrict token sampling to a declared JSON schema, but it does not eliminate the need for a receiver-side Total Recognizer: (i)~production deployments frequently disable strict grammar constraints on mixed prose-plus-tool turns or when calling third-party APIs; (ii)~standard JSON-schema FSMs do not enforce RFC~8259 unique member names or disable downstream \texttt{tool\us indices} filtering; and (iii)~a core LangSec principle~\cite{momot2016} forbids relying on producer-side invariants in place of total recognition at the receiver's trust boundary.

\paragraph{Threats to validity and scope.}
Five boundaries qualify our results: (1)~\emph{Two distinct prototypes:} Exp~2 evaluates our EOS-buffered Total Fail-Closed Recognizer offline, whereas Exp~3's live \texttt{A\us stream\us patched} server tests a minimal Hermes streaming forwarding patch; integrating a full Total Recognizer into SGLang's production server across all 42 detectors remains engineering work. (2)~\emph{AST inheritance lower bound:} our static audit counts syntactic per-class references (20/42), which undercounts subclasses inheriting \texttt{BaseFormatDetector}'s filtering. (3)~\emph{Live model and sample scope:} live SGLang experiments use one open-weight family (Qwen2.5-3B/7B-AWQ) at temperature~0 with direct adversarial prompts and a small campaign session count (6 adversarial, 3 benign); they measure containment under frozen fixtures rather than wild-traffic prevalence. (4)~\emph{Synthetic syntax probes:} Exp~1--2 use constructed boundary strings; across 3,600 natural chat generations we observed 0 duplicate-key or array-argument instances, though adversarial or fine-tuned models can emit them. (5)~\emph{No-eager-dispatch assumption:} Proposition~1 assumes tools execute only after EOS; experimental adapters that dispatch eagerly mid-stream violate atomicity independently of parsing.

\paragraph{Responsible disclosure and reproducibility.}
Every effect remains local to SQLite; no external payment or PII export occurred. All prompts, SHA-256 manifests, trial logs, and independent verifiers are preserved for reproducible review. We are coordinating responsible disclosure with SGLang maintainers covering the streaming flag-bypass bugs, the \texttt{internlm\us detector.py:131} \texttt{KeyError} crash, and the \texttt{qwen25}/\texttt{hermes} malformed fail-open behaviors.

\section{Related Work}\label{sec:related}

\paragraph{LangSec and parser differentials.}
Language-Theoretic Security (LangSec) establishes that input recognition must precede processing via total, unambiguous recognizers, warning that \emph{shotgun parsing}---interleaving parsing with partial semantic checks and ad-hoc error recovery---creates exploitable parser differentials~\cite{bratus2011,sassaman2013,momot2016}. Classic studies demonstrate how ambiguous wire standards such as X.509~\cite{kaminsky2010} and JSON/RFC~8259~\cite{rfc8259,seriot2016} breed cross-parser divergence. In LLM serving, advisories in Agent Router~\cite{agentrouter} and vLLM~\cite{vllm} highlight request- and response-side parser hazards, while SGLang issues document silent unknown-call drops~\cite{sglang12223,sglang40817} and GLM streaming drift~\cite{sglang33902}. Inference-engine fingerprinting~\cite{fingerprint} detects stack differences from outputs, orthogonal to post-parse authorization. Prior deployment studies similarly show that serving-path differences shift safety verdicts at identical weights~\cite{xu2027sameweights} and that chat-template mismatches can silently empty a safety guard's input while still returning a parseable \texttt{safe} verdict~\cite{xu2027emptyconv}. \textsc{CallDiff} applies LangSec directly to the LLM tool-call wire boundary, auditing all 42 SGLang detectors, exposing RFC~8259/malformed fail-open bugs, and demonstrating an EOS-buffered Total Fail-Closed Recognizer.

\paragraph{Tool-call fidelity and agent authorization.}
CanIToolCall~\cite{canitoolcall} and BFCL~\cite{bfcl} benchmark parser conformance and calling accuracy, while Yang et al.~\cite{yang} trace intent-execution correspondence across agent hops. On the authorization side, ScopeGate~\cite{scopegate} distinguishes capability gating from authorization, Cordon~\cite{cordon} stages semantic transactions before commit, and Local Allow, Global Deny~\cite{lagd} studies cross-execution policy composition. Benchmarks such as AgentFuzz~\cite{agentfuzz}, AgentDojo~\cite{agentdojo}, InjecAgent~\cite{injecagent}, and ToolEmu~\cite{toolemu} evaluate prompt injection and tool misuse. \textsc{CallDiff} complements these works from upstream of the gate: even a sound transactional gate fails when a lossy serving parser filters the proposal first.

\section{Conclusion}\label{sec:conclusion}
\textsc{CallDiff} demonstrates that shotgun tool-call parsing in LLM serving engines silently undermines whole-turn authorization. Across 42 audited SGLang~0.5.23 detectors, an 11-parser dynamic matrix, fixed-byte replay, 12 malformed/RFC~8259 syntax-boundary cases, live \texttt{stream=True} verification, and a 404-request live harm battery, we show that silent call loss commits irreversible transactions ($p{=}1.2{\times}10^{-7}$), blinds standing defenses (AUC~0.50, \$1,104 out), and forges clean compliance audits (6/6). While a forwarding flag restores non-streaming protection live, streaming paths and malformed JSON/tag anomalies still fail open. Enforcing whole-turn authorization requires treating the serving parser as part of the authorization boundary and replacing shotgun parsing with a total, fail-closed, declaration-independent recognizer.

\IEEEtriggeratref{15}

\end{document}